\documentclass[11pt,a4paper]{article}

\makeatletter
\let\articlemakecaption\@makecaption
\makeatother
\usepackage{paper}
\makeatletter
\let\@makecaption\articlemakecaption
\makeatother
\usepackage{caption}

\usepackage{mathrsfs}
\usepackage{dsfont}
\usepackage{placeins}
\usepackage{tikz}
\usetikzlibrary{arrows.meta}

\usepackage[nameinlink,noabbrev]{cleveref}
\newcommand{\sectionrefstyle}[1]{%
  \crefname{#1}{\S}{\S}%
  \Crefname{#1}{\S}{\S}%
  \AddToHook{begindocument/end}{%
  \crefformat{#1}{##2\S##1##3}%
  \Crefformat{#1}{##2\S##1##3}%
  \crefmultiformat{#1}{##2\S##1##3}{ and ##2\S##1##3}%
    {, ##2\S##1##3}{, and ##2\S##1##3}%
  \Crefmultiformat{#1}{##2\S##1##3}{ and ##2\S##1##3}%
    {, ##2\S##1##3}{, and ##2\S##1##3}%
  }%
}
\sectionrefstyle{section}
\sectionrefstyle{subsection}
\sectionrefstyle{subsubsection}
\crefname{figure}{Figure}{Figures}
\Crefname{figure}{Figure}{Figures}
\crefname{table}{Table}{Tables}
\Crefname{table}{Table}{Tables}
\crefname{subtable}{Table}{Tables}
\Crefname{subtable}{Table}{Tables}
\crefformat{subtable}{#2Table~#1#3}
\Crefformat{subtable}{#2Table~#1#3}
\crefname{subfigure}{Figure}{Figures}
\Crefname{subfigure}{Figure}{Figures}
\crefformat{subfigure}{#2Figure~#1#3}
\Crefformat{subfigure}{#2Figure~#1#3}
\crefname{appendix}{Appendix}{Appendices}
\Crefname{appendix}{Appendix}{Appendices}
\crefname{subappendix}{Appendix}{Appendices}
\Crefname{subappendix}{Appendix}{Appendices}
\crefname{subsubappendix}{Appendix}{Appendices}
\Crefname{subsubappendix}{Appendix}{Appendices}
\AddToHook{cmd/appendix/after}{%
  \crefalias{section}{appendix}%
  \crefalias{subsection}{subappendix}%
  \crefalias{subsubsection}{subsubappendix}%
}
\crefname{equation}{}{}
\Crefname{equation}{}{}

\usepackage[
  backend=biber,
  style=alphabetic,
  maxalphanames=10,
  maxnames=10
]{biblatex}

\usepackage[final,right]{showlabels}
\makeatletter
\AddToHook{env/equation/after}{%
  \global\let\SL@labelname\relax
}
\makeatother

\AddToHook{env/subtable/begin}{\renewcommand{\showlabelsetlabel}[1]{}}
\AddToHook{env/subfigure/begin}{\renewcommand{\showlabelsetlabel}[1]{}}

\newcommand{\prn}[1]{\left( #1 \right)}
\newcommand{\brk}[1]{\left[ #1 \right]}

\newcommand{\dd}{\ensuremath{\mathop{}\!\mathrm{d}}}
\newcommand{\ii}{\ensuremath{\mathrm{i}}}
\newcommand{\ee}{\ensuremath{\mathrm{e}}}

\DeclareMathOperator{\Tr}{Tr}
\DeclareMathOperator{\vol}{vol}
\DeclareMathOperator*{\Res}{Res}
\renewcommand{\Re}{\operatorname{Re}}
\renewcommand{\Im}{\operatorname{Im}}

\newcommand{\om}{\omega}
\newcommand{\Ns}{N_\star}
\newcommand{\ns}{n_\star}
\newcommand{\cB}{\mathcal{B}}

\title{Precision test of leading stringy corrections in polarized IKKT holography: a tale of two edges}
\author[a]{Hewei Frederic Jia}
\affiliation[a]{Institute for Advanced Study, Tsinghua University, Beijing, 100084, China}
\emailAdd{heweifred@gmail.com}

\abstract{Fuzzy-sphere saddles of the polarized IKKT matrix model are conjectured to be dual to smooth type~IIB geometries determined by an electrostatic potential. We test this duality at order $\alpha'^3$, comparing the planar free energy against the recently completed tree-level correction to type~IIB supergravity. On the matrix model side, Wiener--Hopf factorization localizes the $\zeta(3)$ correction to the edges of each eigenvalue density. On the gravity side, all $31{,}450$ nonzero eight-derivative terms collapse on shell to a total derivative, localizing the $\alpha'^3$ on-shell action to the conductor rims up to a boundary contribution at the asymptotic D-instanton puncture. Both the eigenvalue edges and the conductor rims are branch points of the same holomorphic potential, and the two calculations yield the same residue at each branch point. Using a variational argument and cluster additivity, we argue that boundary and backreaction terms cancel the remaining puncture contribution.}

\begin{document}

\maketitle
\flushbottom

\section{Introduction}
\label{sec:intro}

The polarized IKKT matrix model~\cite{Ishibashi:1996xs,Bonelli:2002mb,Hartnoll:2024csr,Komatsu:2024bop} has recently emerged as the lowest-dimensional, and arguably simplest, holographic system conjectured to possess a genuine string theory dual with a supergravity limit.
Its fuzzy-sphere saddles are dual to smooth Euclidean geometries~\cite{Komatsu:2024bop,Komatsu:2024ydh,DHoker:2026eox,Gibson:2026mqk}, governed by a four-dimensional electrostatic problem.
Quantitative tests of the duality have focused primarily on the two-derivative supergravity limit, matching localized free energies, BPS operator multiplets and correlators against supergravity~\cite{Komatsu:2024ydh,Najafian:2026wld,Ciceri:2026bpf,Guglielmetti:2026esc,VanRaamsdonk:2026miracle,Guica:2026precision}.
The recent completion of the tree-level bosonic $\alpha'^3$ correction to the type~II actions~\cite{Gross:1986iv,Herderschee:2026complete} has already enabled stringy tests across several holographic systems, with the polarized IKKT partition function left as an open application.
In~\cite{VanRaamsdonk:2026miracle} the type~IIB action was also used to compare unprotected three- and four-point functions numerically in the isolated D1-brane limit against Pad\'e-resummed perturbation theory.

We perform an analytic precision test of the leading $\mathcal{O}(\alpha'^3)$ stringy correction $\Delta F$ to the planar free energy of each fuzzy-sphere saddle against the dual type~IIB on-shell action $\Delta I$:
\begin{equation}
  \boxed{\;
    \Delta F = \Delta I = \frac{2\zeta(3)}{9\pi^2\alpha'}\sum_{a}\ee^{-2\Phi}\,r_6^2\,\Big|_{\text{rim }a}\,.
  \;}
  \label{eq:headline}
\end{equation}
Here $a$ labels the fuzzy-sphere species, each dual to a conducting ball in the electrostatic formulation, and each rim is a smooth $S^6$ in ten dimensions with dilaton $\Phi$ and string-frame radius $r_6$.
In the matrix model, Wiener--Hopf factorization localizes the $\zeta(3)$ correction to the two edges of each eigenvalue density.
In type~IIB, the entire eight-derivative integrand collapses on shell to a total derivative, and the associated on-shell action localizes to the conductor rims, up to a flux term at the D-instanton puncture.
Both the matrix-model eigenvalue edges and the bulk conductor rims are the branch points of the same holomorphic potential $W(w)$, and both calculations reduce to the residue of $(W'')^2\dd w$ there.
Using a variational argument and cluster additivity, we argue that the puncture flux term is precisely canceled by boundary and backreaction terms at the D-instanton puncture, leaving only the rim residues in \cref{eq:headline}.

\begin{figure}[!t]
  \centering
\definecolor{matblue}{RGB}{38,84,140}
\definecolor{gravbrown}{RGB}{120,85,40}
\definecolor{rimred}{RGB}{190,30,45}
\begin{tikzpicture}[x=1cm,y=0.92cm,font=\footnotesize,
    >={Stealth[length=1.7mm,width=1.4mm]},
    edge/.style={circle,fill=rimred,inner sep=0pt,minimum size=4pt},
    lead/.style={->,rimred,line width=0.45pt,shorten >=3.5pt},
    aside/.style={font=\scriptsize,text=black!60,inner sep=1.5pt}]
  \def\X{6.7}\def\Y{4.3}
  \def\ra{2.45}\def\ha{1.0}\def\rb{3.6}\def\hb{2.5}
  \begin{scope}
    \clip (\X,0) arc [start angle=0,end angle=180,x radius=\X,y radius=\Y] -- cycle;
    \fill[matblue!7] (-\X,0) rectangle (0,\Y);
    \fill[gravbrown!10] (0,0) rectangle (\X,\Y);
  \end{scope}
  \draw[gravbrown,densely dashed,line width=0.6pt]
    (\X,0) arc [start angle=0,end angle=90,x radius=\X,y radius=\Y];
  \draw[matblue!45,densely dotted,line width=0.6pt]
    (0,\Y) arc [start angle=90,end angle=180,x radius=\X,y radius=\Y];
  \draw[black!65,line width=0.6pt] (-\X,0) -- (\X,0);
  \draw[black!65,line width=0.6pt] (0,0) -- (0,\Y);
  \node[below left,inner sep=3pt] at (\X+0.1,0) {$\rho=\Re w$};
  \node[above,inner sep=2pt] at (0,\Y) {$z=\Im w$};
  \foreach \r/\h/\amp in {\ra/\ha/0.72,\rb/\hb/0.92}{
    \fill[matblue!25] plot[domain=-\r:0,samples=60] (\x,{\h+\amp*(1-(\x/\r)^2)^1.5})
      -- (0,\h) -- (-\r,\h) -- cycle;
    \draw[matblue,line width=0.6pt] plot[domain=-\r:0,samples=60] (\x,{\h+\amp*(1-(\x/\r)^2)^1.5});
    \draw[matblue,line width=0.8pt] (-\r,\h) -- (0,\h);
    \draw[black,line width=2.2pt] (0,\h) -- (\r,\h);
    \draw[black!45,densely dotted] (\r,\h) -- (\r,0);
  }
  \foreach \t in {0.05,0.13,0.21,0.29,0.38,0.47,0.57,0.68,0.81}{
    \fill[matblue] (-\t*\ra,\ha) circle (1.1pt);
    \fill[matblue] (-\t*\rb,\hb) circle (1.1pt);
  }
  \node[matblue] at (-0.95,\ha+0.33) {$f_1$};
  \node[matblue] at (-1.3,\hb+0.4) {$f_2$};
  \node[above right,inner sep=2.5pt] at (0,\ha+0.02) {$\tfrac12N_1$};
  \node[above right,inner sep=2.5pt] at (0,\hb+0.02) {$\tfrac12N_2$};
  \node[below,inner sep=3pt] at (\ra,0) {$\rho_1$};
  \node[below,inner sep=3pt] at (\rb,0) {$\rho_2$};
  \foreach \r/\h in {\ra/\ha,\rb/\hb}{
    \node[edge] at (-\r,\h) {};
    \node[edge] at (\r,\h) {};
    \draw[rimred,line width=0.7pt,->] (\r-0.21,\h+0.15) arc [start angle=146,end angle=-146,radius=2.5mm];
  }
  \node[rimred,align=center] (mm) at (-4.85,1.2) {phase mismatch\\at eigenvalue edges};
  \draw[lead] (mm.east) -- (-\ra,\ha);
  \draw[lead] (mm.north) -- (-\rb,\hb);
  \node[rimred,align=center] (gr) at (4.85,1.2) {flux through\\conductor rims};
  \draw[lead,shorten >=9pt] (gr.west) -- (\ra,\ha);
  \draw[lead,shorten >=9pt] (gr.north) -- (\rb,\hb);
  \node[aside,anchor=west] at (0.04,1.87) {$S^6\to0$};
  \node[aside,anchor=north] at (1.75,\hb-0.06) {$S^2\to0$};
  \node[aside,anchor=south] at (1.25,0.03) {$S^2\to0$};
  \node[gravbrown] (pu) at (2.2,3.24) {D-instanton puncture};
  \draw[->,gravbrown,line width=0.45pt] (pu.north) -- (2.5,3.97);
  \node[matblue,anchor=north west,align=left,inner sep=0pt] at (-\X,\Y+0.35)
    {\textbf{matrix model}};
  \node[gravbrown,anchor=north east,align=right,inner sep=0pt] at (\X,\Y+0.35)
    {\textbf{type IIB}};
\end{tikzpicture}
  \caption{Two-species saddle in the upper half of the $w=\rho+\ii z$ plane. Left: matrix-model eigenvalue densities $f_a$. Right: dual conducting balls in type~IIB. Both $\alpha'^3$ calculations localize to the same branch points shown in red.}
  \label{fig:edges}
\end{figure}
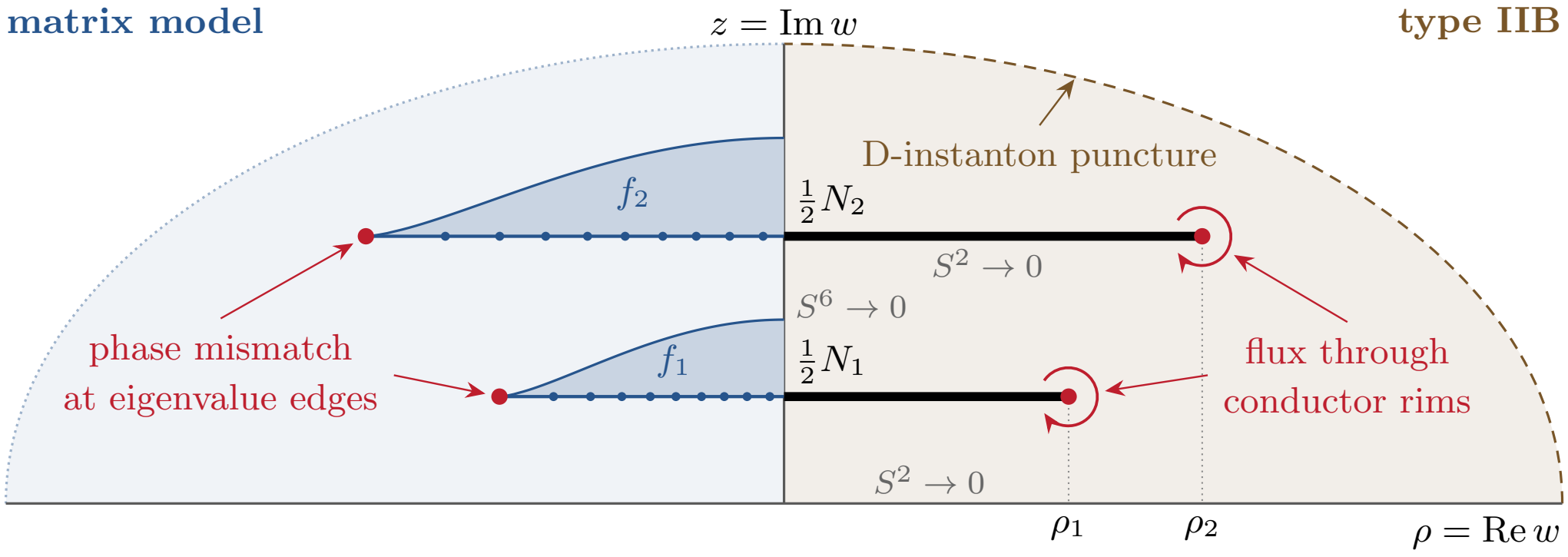

Additional technical details and verification codes are in the companion repository.\footnote{\url{https://github.com/heweifred/polarized-ikkt-alpha3}}

\section{The matrix model computation}
\label{sec:matrix}

\paragraph{Localized partition function.}
The model is an integral over ten bosonic and sixteen fermionic Hermitian $N\times N$ matrices.
In the normalization of~\cite{Najafian:2026wld}, its bosonic action is
\begin{equation}
  S_{\mathrm{b}} = \Tr\prn{-\frac14\sum_{A,B=1}^{10}[X_A,X_B]^2 + \frac{\om^2}{3}\sum_{i=1}^{3}X_i^2 + \frac{\om^2}{9}\sum_{p=4}^{10}X_p^2 + \frac{8\ii\om}{3}\,[X_1,X_2]X_3}\,,
  \label{eq:action}
\end{equation}
where $\om$ is the only coupling.\footnote{The coupling of~\cite{Hartnoll:2024csr,Komatsu:2024bop,Komatsu:2024ydh} is $\Omega=\tfrac83\om$.}
Its supersymmetric saddles are fuzzy spheres, $X_i=\om L_i$ with $L_i$ an $N$-dimensional representation of $\mathfrak{su}(2)$.
For $\ns$ copies of the irreducible representation of dimension $\Ns$, localization leaves one integral per block~\cite{Komatsu:2024ydh,Najafian:2026wld},
\begin{equation}
  Z_{\mathcal{R}} = C_{\mathcal{R}}\ee^{\frac{\om^4}{72}\ns(\Ns^3-\Ns)}
  \!\!\!\int\!\!\dd^{\ns}\!\rho\,\ee^{-\frac{\om^4}{6}\Ns\sum_i\!\rho_i^2}
  \!\prod_{i<j}\!\prod_{J=0}^{\Ns-1}\!
  \frac{[J^2+\rho_{ij}^2]\bigl[(J+\frac23)^2+\rho_{ij}^2\bigr]^3}
       {[(J+1)^2+\rho_{ij}^2]\bigl[(J+\frac13)^2+\rho_{ij}^2\bigr]^3},
  \label{eq:localized-Z}
\end{equation}
where $\rho_{ij}=\rho_i-\rho_j$, the eigenvalue of $X_{10}$ on block $i$ is $\om\rho_i$, and $C_{\mathcal{R}}$ does not depend on $\om$.

\paragraph{Planar limit.}
We take $\ns,\omega \to \infty$ with $\ns/\om^4$ and $\Ns$ fixed, and then expand at large $\Ns$ with $\xi=\ns/(\om^4\Ns^5)$ fixed.
The eigenvalues condense into a density $f(\rho)\ge0$ with $\int f\,\dd\rho=\ns$.
Up to the $\om$-independent constant $-\log C_{\mathcal{R}}$, the free energy at rank $N=\ns\Ns$ is $F=-\log Z_{\mathcal{R}}=\min_f\mathcal{E}[f]$.
With $\langle f,g\rangle=\int f(\rho)g(\rho)\,\dd\rho$ and $(vf)(\rho)=\int v(\rho-\rho')f(\rho')\,\dd\rho'$, the energy functional is
\begin{equation}
  \mathcal{E}[f] = -\frac{\om^4\ns}{72}\prn{\Ns^3-\Ns} + \frac{\om^4\Ns}{6}\int\dd\rho\,\rho^2f(\rho)
  + \frac12\,\langle f,v f\rangle\,.
  \label{eq:functional}
\end{equation}
In momentum space, with $\widehat v(p)=\int\dd\rho\,\ee^{-\ii p\rho}\,v(\rho)$, the interaction kernel is given by
\begin{equation}
  \widehat v(p) = \frac{2\pi}{27}\,\lvert p\rvert\prn{1-\ee^{-\Ns\lvert p\rvert}}D(p)\,,
  \qquad
  D(p) = \frac{\brk{\sinh(p/6)/(p/6)}^3}{\sinh(p/2)/(p/2)}\,.
  \label{eq:kernel}
\end{equation}
Inside the cut, whose length is of order $\Ns$, momenta are of order $1/\Ns$.
Directly expanding the form factor gives $D=1-\frac{p^2}{36}+\frac{7p^4}{9720}+\dots$, with only rational coefficients and no $\zeta(3)$.

\paragraph{Holomorphic potential.}
Setting $D\to1$ and $\Ns^3-\Ns\to\Ns^3$ gives the supergravity limit. We denote the associated energy functional as $\mathcal{E}_0$, the kernel as $v_0$, the minimizer as $f_\star$, and the free energy as $F_0$. It will be convenient to introduce the holomorphic potential of~\cite{Najafian:2026wld}, with real and imaginary axes exchanged,
\begin{equation}
  W(w) = -\frac{3\ii}{8}\,\om^4w^4 + G\Bigl(w-\frac{\ii}{2}\Ns\Bigr) - G\Bigl(w+\frac{\ii}{2}\Ns\Bigr)\,,
  \qquad
  G(w) = \int\!\frac{f_\star(\rho')\,\dd\rho'}{w-\rho'}\,.
  \label{eq:W-single}
\end{equation}
It has a cut at height $\Im w=\tfrac12\Ns$ for $\lvert\Re w\rvert<\rho_\star$, and a mirror cut in the lower half plane.
Near the edge of the eigenvalue distribution,
\begin{equation}
  f_\star(\rho)\simeq\frac{2\kappa_\star}{3\pi}\,\prn{\rho_\star-\lvert\rho\rvert}^{3/2}\,,
  \qquad
  W''(w)\simeq\frac{\kappa_\star}{2}\,(w-w_\star)^{-1/2}\,,
  \qquad
  w_\star=\rho_\star+\frac{\ii}{2}\Ns\,,
  \label{eq:edge-law}
\end{equation}
with $\Res_{w_\star}(W'')^2\dd w=\kappa_\star^2/4$.

\paragraph{Phase mismatch at eigenvalue edges.}
The form factor admits a Wiener--Hopf factorization with $\zeta(3)$ in the phase:
\begin{equation}
  D(p) = \cB(\ii p)\,\cB(-\ii p)\,,
  \qquad
  \cB(s) = \frac{\Gamma\bigl(1+\frac{s}{2\pi}\bigr)}{\Gamma\bigl(1+\frac{s}{6\pi}\bigr)^3}
  = \exp\Bigl(\frac{s^2}{72}-\frac{\zeta(3)}{27\pi^3}\,s^3+\dots\Bigr)\,.
  \label{eq:wh-factor}
\end{equation}
With $\partial=\partial_\rho$, the planar energy functional admits the exact rewriting
\begin{equation}
  \mathcal{E}[f] = \mathcal{E}_0\bigl[\cB(\pm\partial)f\bigr] + \frac{\om^4N}{108}\,.
  \label{eq:shift}
\end{equation}
Naively $\cB(\pm\partial)^{-1}f_\star$ solves the minimization problem, but this is not a valid density.
Because $\cB(s)$ is analytic and zero-free for $\Re s\ge0$ with $\cB(s)\sim 3\sqrt{3}\,s^{-1}\ee^{\ell s}$ at large $s$ and $\ell=\frac{\log 3}{2\pi}$, each operator $\cB(\pm\partial)^{-1}$ acts one-sidedly: it keeps one edge sharp while shifting it inward by $\ell$, and spills an inadmissible negative tail past the opposite edge.
Different factors are therefore needed at the two ends, and the $\zeta(3)$ term is the phase mismatch between them.\footnote{See~\cite{Chen-Lin:2014dvz,Herderschee:2026complete} for a related Wiener--Hopf endpoint analysis of $\zeta(3)$ corrections in $\mathcal{N}=2^*$ super Yang--Mills.}

We split $f_\star=f_{\mathrm{L}}+f_{\mathrm{R}}$ smoothly, one endpoint in each part, and take the trial density $\tilde f=\cB(\partial)^{-1}f_{\mathrm{L}}+\cB(-\partial)^{-1}f_{\mathrm{R}}$ as an approximation to the true minimizer.
This gives $F=F_0+\frac{\om^4N}{108}+\Delta F+\dots$, with $\Delta F$ given by the cross term
\begin{equation}
  \Delta F
  = \Bigl\langle f_{\mathrm{R}},\,v_0\Bigl[\frac{\cB(-\partial)}{\cB(\partial)}-1\Bigr]f_{\mathrm{L}}\Bigr\rangle
  \simeq \frac{2\zeta(3)}{27\pi^3}\bigl\langle f_{\mathrm{R}},\,v_0\,\partial^3f_{\mathrm{L}}\bigr\rangle\,.
  \label{eq:mismatch}
\end{equation}
This pairing is independent of how $f_\star$ is split and receives contributions only from the endpoint singularities, reducing to a local edge limit of $f_\star''$:
\begin{equation}
  \Delta F
  = \frac{2\zeta(3)}{3^6\pi}\lim_{\rho\to\rho_\star^-}(\rho_\star-\rho)\bigl(f_\star''(\rho)\bigr)^2
  = \frac{2\zeta(3)}{3^6\pi^3}\Res_{w_\star}\,(W'')^2\dd w\,.
  \label{eq:single-residue}
\end{equation}
The three terms of $F$ are of relative order $1$, $\Ns^{-2}$ and $\Ns^{-3}$.
Since the phase is odd in $s$, there is no term of order $\Ns^{-4}$, and the next one is of order $\Ns^{-5}$.
Because the residual force on $\tilde f$ is of relative order $\Ns^{-3}$, relaxing $\tilde f$ to the true minimizer lowers the energy only quadratically, at order $\Ns^{-6}$.

\paragraph{The term $\om^4N/108$.}
This term is linear in $N$, common to all saddles at fixed rank, and is not a bulk stringy correction.
In two-derivative supergravity it is absorbed by the constant axion offset $\eta=-\om^4/4$ of~\cite{Najafian:2026wld}, which shifts the free energy by $-\eta N/27$ while leaving the field strengths and the tree-level $\alpha'^3$ action unchanged.

\paragraph{Multi-species.}
A general saddle has $n_a$ blocks of dimension $N_a$, with $a=1,\dots,M$ and $N=\sum_an_aN_a$.
We take the planar limit first and then scale all $N_a$ uniformly at fixed distinct ratios $N_a/N_b$ and fixed positive $n_a/(\om^4N_a^5)$, keeping the eigenvalue cuts regular and separated.
In place of $f_\star$, each species has a density $f_a$ with resolvent $G_a$, and
\begin{equation}
  \begin{gathered}
    \widehat v_{ab}(p) = \frac{2\pi}{27}\,\lvert p\rvert\prn{\ee^{-\lvert p\rvert\lvert N_a-N_b\rvert/2}-\ee^{-\lvert p\rvert(N_a+N_b)/2}}D(p)\,,\\
    W(w) = -\frac{3\ii}{8}\,\om^4w^4 + \sum_{a=1}^{M}\Bigl[G_a\Bigl(w-\frac{\ii}{2}N_a\Bigr)-G_a\Bigl(w+\frac{\ii}{2}N_a\Bigr)\Bigr]\,.
  \end{gathered}
  \label{eq:W}
\end{equation}
Since every pair shares the same $D(p)$, the single-species result \cref{eq:single-residue} generalizes to a sum over the edge points $w_a=\rho_a+\frac{\ii}{2}N_a$,
\begin{equation}
  \Delta F = \frac{2\zeta(3)}{3^6\pi^3}\sum_{a=1}^{M}\Res_{w_a}\,(W'')^2\dd w\,,
  \label{eq:rim-sum}
\end{equation}
with $\Res_{w_a}(W'')^2\dd w=\kappa_a^2/4$.

\section{The type IIB computation}
\label{sec:bulk}

\paragraph{Ten-dimensional background.}
The dual geometries consist of $S^2\times S^6$ warped over a two-dimensional base $\Sigma$ with coordinates $(\rho,z)$, completely determined by a single potential $V(\rho,z)$~\cite{Komatsu:2024bop,Komatsu:2024ydh,Najafian:2026wld}.
With $\Delta_V=3V_\rho V_{zz}+\rho(V_{\rho z}^2+V_{zz}^2)$, the string-frame metric and active fields are
\begin{equation}
  \begin{aligned}
    \dd s^2 &= 2\pi\alpha'\sqrt{\frac{3V_\rho+\rho V_{zz}}{\rho V_{zz}}}
    \brk{-\frac{V_{zz}}{V_\rho}\prn{\dd\rho^2+\dd z^2}-\frac{\rho V_\rho V_{zz}}{\Delta_V}\,\dd\Omega_2^2+3\rho\,\dd\Omega_6^2}\,,\\
    \ee^{\Phi} &= -54\pi\,\frac{3V_\rho+\rho V_{zz}}{\rho\sqrt{-3\Delta_VV_\rho V_{zz}}}\,,
    \quad
    C_0 = -\frac{\ii}{54\pi}\,\frac{3V_\rho(V_z+\rho V_{\rho z})+\rho V_zV_{zz}}{3V_\rho+\rho V_{zz}}\,,\\
    B_2 &= -2\pi\alpha'\Bigl(z-\frac{\rho V_\rho V_{\rho z}}{\Delta_V}\Bigr)\vol_{S^2}\,,
    \quad
    C_2 = \frac{\ii\alpha'}{27}\Bigl[V-\frac{\rho V_\rho}{\Delta_V}(V_zV_{\rho z}-3V_\rho V_{zz})\Bigr]\vol_{S^2}\,,
  \end{aligned}
  \label{eq:background}
\end{equation}
with $C_0$ and $C_2$ purely imaginary on this smooth Euclidean branch.
The potential $V$ obeys the four-dimensional axisymmetric Laplace equation $V_{\rho\rho}+\frac{2}{\rho}V_\rho+V_{zz}=0$. The combination $\rho V$ is harmonic in the $(\rho,z)$ plane, and identified with the matrix-model potential \cref{eq:W} via~\cite{Najafian:2026wld},
\begin{equation}
  \rho\,V(\rho,z) = \Re W(w)\,,
  \qquad
  w = \rho + \ii z\,.
  \label{eq:V-W}
\end{equation}
The cuts of \cref{eq:W} become conducting balls of radius $\rho_a$ at heights $z=\tfrac12N_a$ above a grounded plane at $z=0$, and $\Sigma$ is the quadrant $\rho,z>0$ with the balls removed; $S^6$ shrinks smoothly on the axis $\rho=0$, while $S^2$ shrinks on the plane and on the conductors.

\paragraph{Reduction to conductor rims.}
The leading tree-level correction is~\cite{Gross:1986iv,Herderschee:2026complete}
\begin{equation}
  I_8 = -\frac{\zeta(3)\,\alpha'^3}{3\cdot2^{11}\,(2\pi)^7\alpha'^4}\int\dd^{10}x\sqrt{g_E}\;\ee^{-3\Phi/2}L_8\,,
  \qquad
  L_8 = t_8t_8R^4-\frac18\,\epsilon_{10}\epsilon_{10}R^4+\dots\,,
  \label{eq:I8}
\end{equation}
where $g_E=\ee^{-\Phi/2}g_{\mathrm{str}}$ is the Einstein metric and the dots contain the other bosonic fields.
On our backgrounds $F_5=0$, and reflections of the $S^6$ remove the parity-odd terms, leaving $33{,}506$ terms, of which $31{,}450$ are nonzero at generic points of the solution family.

Remarkably, two independent identities reduce this entire sum to residues at the conductor rims and a flux at the puncture.
First, on any solution $\psi_0$ of the form \cref{eq:background}, the integrand integrated over $S^2\times S^6$ collapses to an exact two-form $\dd\beta$ on $\Sigma$, where the one-form $\beta$ is local in $V$ and its derivatives.
We do not have a simple conceptual explanation of this collapse. It relies on the Laplace equation for $V$ and fails off shell.
Moreover, $\beta$ can be chosen so that its flux vanishes along the axis $\rho=0$, the grounded plane $z=0$, and both faces of every conductor, leaving only the rims and a cutoff sphere $\lvert w\rvert=\Lambda$ around the asymptotic D\nobreakdash-instanton puncture,
\begin{equation}
  I_8[\psi_0] = \int_\Sigma\dd\beta
  = \sum_{a=1}^{M}\oint_{w_a}\beta + \oint_{\lvert w\rvert=\Lambda}\beta\,.
  \label{eq:stokes}
\end{equation}

Second, even though $\dd\beta$ is smooth at each rim $w_a$, the global primitive $\beta$ develops a simple pole,
\begin{equation}
  \beta = -\frac{\zeta(3)}{3^6\pi^4}\,\Im\bigl[(W'')^2\dd w\bigr] + \text{exact} + \text{regular}\,.
  \label{eq:rim-form}
\end{equation}
Although the ten-dimensional geometry around $w_a$ is smooth $\mathbb{R}^4\times S^6$ and the integrand $\dd\beta$ is smooth there, the global primitive $\beta$ cannot extend smoothly across the rim and carries a finite flux around it.
Any regular field redefinition or covariant total derivative shifts $\beta$ by a smooth form whose flux around a shrinking loop vanishes, so the rim residues are scheme-invariant.
With the orientation induced from $\Sigma$, each rim contributes $\frac{2\zeta(3)}{3^6\pi^3}\Res_{w_a}(W'')^2\dd w$, matching the matrix-model residue \cref{eq:rim-sum} identically.
At the rim $r_6^2=6\pi\alpha'\rho_a$ and $\ee^{2\Phi}=1944\pi^2\rho_a/\kappa_a^2$, and eliminating $\kappa_a^2$ yields \cref{eq:headline}, where $\ee^{-2\Phi}r_6^2/\alpha'$ is the natural coefficient of a four-derivative term on $\mathbb{R}^4$ after reducing on $S^6$.

\paragraph{Cancellation at the D-instanton puncture.}
The remaining term in \cref{eq:stokes} is the puncture flux $\oint_{\lvert w\rvert=\Lambda}\beta$, which diverges as $\Lambda^2$ and carries a large finite geometry-dependent part. We will argue this is precisely canceled by boundary and backreaction terms at the D-instanton puncture.

Unlike standard holographic tests where the first-order backreaction $\psi_1$ decays at the boundary and drops out~\cite{Herderschee:2026ygp,Herderschee:2026complete}, here $\psi_1$ stays finite on the cutoff sphere $\lvert w\rvert=\Lambda$ of string-frame radius $L^2\sim\alpha'\sqrt{N}/(\om^2\Lambda^2)\gg\alpha'$~\cite{Komatsu:2024bop,Guica:2026precision}.
Six extra derivatives in $I_8$ bring $(\alpha'/L^2)^3\propto\Lambda^6$, while two extra powers of three-form flux bring $\epsilon_\Lambda=N/(\om^4\Lambda^6)\propto\Lambda^{-6}$, so $\psi_1/\psi_0\sim(\alpha'/L^2)^3\,\epsilon_\Lambda\sim\om^2/\sqrt{N}$ is independent of $\Lambda$.
At fixed brane charges $(n_a,N_a)$~\cite{Najafian:2026wld,Guglielmetti:2026esc}, $\psi_1$ therefore enters through the two-derivative boundary momentum $\Pi_2[\psi_1]$,
\begin{equation}
  \Delta I = I_8[\psi_0] + \underbrace{I_8^{\mathrm{bdy}}[\psi_0]+\Pi_2[\psi_1]}_{\text{puncture}}\,,
  \label{eq:puncture-action}
\end{equation}
together with the eight-derivative boundary term $I_8^{\mathrm{bdy}}$ on the cutoff sphere.\footnote{At two derivatives, fixing the brane charges $(n_a,N_a)$ requires a Legendre transform for the RR potentials on the conducting balls~\cite{Najafian:2026wld,Guglielmetti:2026esc}; by stationarity of the two-derivative action, first-order shifts of those potentials drop out at order $\alpha'^3$, leaving no interior contribution to $\Pi_2[\psi_1]$.}

The eight-derivative boundary term is not known in closed form. We proceed with a variational argument similar to the one in~\cite{Herderschee:2026ygp}. Assuming a local boundary action $I_8^{\mathrm{bdy}}$ gives a well-posed variational principle along the corrected backgrounds at fixed $\om$ and $N$, varying the higher multipoles of $V$ eliminates $I_8^{\mathrm{bdy}}$ via
\begin{equation}
  \delta\bigl(I_8^{\mathrm{bdy}}[\psi_0]+\Pi_2[\psi_1]\bigr) = -\Theta_8[\delta\psi_0]-\varpi_2(\delta\psi_0,\psi_1)\,,
  \label{eq:stationarity}
\end{equation}
where $\Theta_8$ is the boundary term in the variation of $I_8$ and $\varpi_2$ is the two-derivative symplectic form on the cutoff sphere.
Solving the coupled linearized ten-dimensional equations near the puncture sourced by the $504$ leading terms of $I_8$ yields an explicit particular solution $\psi_1$, and evaluating both fluxes on the cutoff sphere confirms
\begin{equation}
  \Theta_8[\delta\psi_0]+\varpi_2(\delta\psi_0,\psi_1) = \delta\!\oint_{\lvert w\rvert=\Lambda}\!\beta\,.
  \label{eq:puncture-cancel}
\end{equation}
Neither $\Theta_8$ nor $\varpi_2$ matches the puncture flux alone, and their sum reproduces the variation of the primitive $\beta$ identically.

Two potential obstructions arise from an integration constant in \cref{eq:stationarity,eq:puncture-cancel}, and a homogeneous-mode ambiguity in $\psi_1$:
\begin{equation}
  \Delta I - \sum_{a=1}^{M}\oint_{w_a}\beta
  = c_1\,\om^{14/3}N^{5/6} + c_2\,\frac{\om^2}{\sqrt{N}}\,\om\partial_\om F_0\,.
  \label{eq:integration-constants}
\end{equation}
Each local covariant boundary term analytic in the flux on the point-dipole cutoff sphere scales as $\Lambda^{14-6m}$ with integer $m\ge0$, forbidding $m=7/3$ and setting $c_1=0$ at fixed axion offset $\eta$.
The global $1/\sqrt{N}$ factor in $c_2$ violates cluster additivity for small separated balls, setting $c_2=0$.
We thus arrive at the match in \cref{eq:headline}.

\section{Discussion}
\label{sec:discussion}

The matrix-model mechanism of \cref{sec:matrix} also governs the expansion through order $N_a^{-5}$.
Since string-frame distances squared in \cref{eq:background} grow linearly with $N_a$, powers of $1/N_a$ directly count powers of $\alpha'$ in the dual string theory, with the relative $N_a^{-2}$ term $\om^4N/108$ absorbed into the constant axion source rather than a bulk $\alpha'^2$ interaction.
As seen in \cref{sec:matrix}, $\log\bigl[\cB(-s)/\cB(s)\bigr]=\frac{2\zeta(3)}{27\pi^3}\,s^3+\frac{\zeta(5)}{81\pi^5}\,s^5+\dots$ is odd in $s$, so there is no correction at relative order $N_a^{-4}$, mirroring the absence of tree-level $D^2R^4$~\cite{Green:1999pu,Green:2005ba}.
Because relaxing the trial density $\tilde f$ to the true minimizer enters only at order $N_a^{-6}$, the reduction to local edge residues persists at order $N_a^{-5}$, where the $s^5$ term of $\cB(-s)/\cB(s)$ gives
\begin{equation}
  \Delta F^{(5)} = -\frac{\zeta(5)}{3^7\pi^5}\sum_{a=1}^{M}\Res_{w_a}\,(W''')^2\dd w\,,
  \label{eq:zeta5}
\end{equation}
which should be reproduced by tree-level $D^4R^4$ and its supersymmetric completion. At order $N_a^{-6}$ the present edge-residue argument ceases to apply, and relaxation of the density can contribute at the same order.
This mirrors type~IIB string theory at order $\alpha'^6\zeta(3)^2$, where the free energy receives both the local $D^6R^4$ term~\cite{Green:2005ba} and the non-local quadratic backreaction of $\psi_1$ exchanging supergravity modes across the bulk.

\acknowledgments We acknowledge support from the Tsinghua Shuimu scholar program. We made significant use of AI tools (Gemini, ChatGPT and Claude) to assist with technical analysis, literature review and manuscript preparation. We take responsibility for the results.

\FloatBarrier
\printbibheading
\printbibliography[heading=none]

\end{document}